\documentclass[aps,reprint,prd,superscriptaddress,nofootinbib]{revtex4-2}

\usepackage{amsmath,amssymb,amsfonts,mathrsfs,mathtools}

\usepackage{physics}
\usepackage{xcolor}
\usepackage[colorlinks=true,citecolor=blue]{hyperref}
\usepackage{orcidlink}

\begin{document}

\title{Type D accelerating Taub--NUT spacetimes dressed with conformal scalar fields}

\author{Jos\'e \surname{Barrientos}\,\orcidlink{0000-0003-3445-8151}}
\email{josebarrientos@udec.cl}
\affiliation{Vicerrector\'ia de Investigaci\'on y Postgrado, Universidad de La Serena, La Serena 1700000, Chile}

\author{Borja \surname{Diez}\,\orcidlink{0009-0004-3805-4036}}
\email{borja.diez@cinvestav.mx}
\affiliation{Departamento de F\'{\i}sica, Cinvestav, Av.~IPN 2508, 07360, CDMX, M\'exico}

\author{Keanu \surname{M\"{u}ller}\,\orcidlink{0009-0007-1048-1847
}}
\email{keanumuller2016@udec.cl}
\affiliation{Departamento de F\'{\i}sica, Universidad de Concepci\'{o}n, Casilla,160-C, Concepci\'{o}n, Chile.}
\affiliation{Institute of Mathematics of the Czech Academy of Sciences, {\v Z}itn{\'a} 25, 115 67 Praha 1, Czech Republic}

\begin{abstract}
We revisit the Pleba\'nski--Demia\'nski family of Anabal\'on and Maeda endowed with a self-interacting conformally coupled scalar field. A suitable parametrization reveals an accelerating Taub--NUT solution with a cosmological constant, generically of Petrov type D, providing an algebraically special counterpart to previously known type I configurations. We investigate its geometric and causal properties, recover several known limiting solutions, and construct its dyonic generalization. Furthermore, we establish an obstruction to a Kerr-like extension within the Carter ansatz, showing that nonvanishing mass and rotation force any stationary and axisymmetric scalar field to be constant. Finally, through a conformal mapping, we extend the construction to theories with a super-renormalizable scalar potential. In the vanishing-NUT limit, we identify distinct parameter regimes describing an accelerating traversable AdS wormhole and a cosmological bounce.
\end{abstract}

\maketitle

\section{Introduction}\label{sec:intro}
Exact solutions play a fundamental role in general relativity and its extensions, providing valuable insights into the nonlinear structure of gravitational theories and the physical properties of compact objects. Among the broad spectrum of known solutions, algebraically special spacetimes occupy a distinguished position because of their remarkable geometric properties and the simplifications they introduce to the gravitational field equations. In particular, Petrov type D geometries, characterized by two repeated principal null directions of the Weyl tensor, encompass many of the most physically relevant black hole solutions, including the Schwarzschild~\cite{Schwarzschild:1916uq}, Kerr~\cite{Kerr:1963ud}, Reissner-Nordström, and Taub-Newman-Unti-Tamburino (Taub--NUT)~\cite{Taub:1950ez,Newman:1963yy} families. Their algebraic structure is closely related to the separability of the equations governing geodesic motion and field propagation on these backgrounds~\cite{Carter:1968ks}, making them particularly appealing for investigating gravitational dynamics.

A prominent realization of this class is provided by the Plebański--Demiański (PD) family~\cite{Plebanski:1976gy}, which unifies rotating~\cite{Kerr:1963ud,Newman:1965my}, accelerating~\cite{Weyl:1917gp,Kinnersley:1970zw}, and electrically and magnetically charged black holes, incorporating a NUT parameter and a cosmological constant within a common geometric framework. Despite its remarkable generality, the physical interpretation of particular sectors of the PD family can be obscured by the choice of parametrization. In particular, Ref.~\cite{Astorino:2024bfl} introduced a representation in which the accelerating NUT sector is obtained by setting the Kerr rotation parameter to zero. Explicit coordinate transformations relating the Plebański--Demiański, Griffiths--Podolský, and Astorino representations were subsequently derived in Refs.~\cite{Ovcharenko:2024yyu,Ovcharenko:2025fxg}, establishing their local equivalence even in the presence of a nonvanishing cosmological constant. These results show that the accelerating NUT sector can be recovered within the PD framework by appropriately identifying coordinates and parameters. They also motivate revisiting its conformally scalar-dressed counterpart to make the corresponding physical sector and its limiting configurations explicit. A recent analysis of the vacuum type D accelerating Taub--NUT spacetime has further clarified its horizon geometry, null geodesics, and causal structure, and distinguished it from the type I family~\cite{Hong:2026wjm}.

It is therefore natural to ask whether the rich structure of type D geometries persists beyond Einstein gravity, particularly in the presence of additional gravitational degrees of freedom. Scalar-tensor theories provide a natural framework for addressing this question, as they extend the gravitational sector by introducing scalar fields that may couple nonminimally to curvature while retaining a geometrically meaningful description of gravitational interactions. Such couplings can substantially modify the field equations, allowing nontrivial scalar configurations and new branches of exact solutions absent in minimally coupled Einstein gravity. The construction of scalar-dressed type D spacetimes is thus of particular interest, both for understanding the compatibility between algebraic specialty and nontrivial scalar hair and for exploring whether acceleration, rotation, and NUT charge can coexist with additional scalar degrees of freedom.

In particular, when conformally coupled scalar fields supplement gravitational theories, a remarkably broad class of exact solutions can be constructed~\cite{Bekenstein:1974sf,Martinez:2002ru,Martinez:2005di,Charmousis:2009cm,Bardoux:2013swa,Astorino:2014mda,Anabalon:2009qt,Cisterna:2021xxq,Caceres:2020myr,Barrientos:2022avi,Aviles:2018vnf,Cisterna:2023uqf,Bravo-Gaete:2025vyd,Barrientos:2023tqb,Arratia:2020hoy,Corral:2025npd,Canfora:2025gwm,deHaro:2006ymc,Aviles:2026fsf,Ayon-Beato:2026uxb}. In the asymptotically flat case, and in the absence of a scalar self-interaction potential, a celebrated black hole solution was independently discovered by Bekenstein \cite{Bekenstein:1974sf} and by Bocharova, Bronnikov, and Melnikov \cite{Bocharova:1970}. Commonly called the BBMB black hole, this solution features a scalar field that diverges at the event horizon despite the geometry's regularity. By introducing a positive cosmological constant together with a quartic scalar self-interaction potential, Martínez, Troncoso, and Zanelli (MTZ) constructed a black hole solution \cite{Martinez:2002ru} in which the scalar singularity is hidden behind the event horizon. This construction was subsequently extended to electrically charged topological black holes with a negative cosmological constant \cite{Martinez:2005di}.

The integrability properties of this theory have since been extensively explored, yielding a wide variety of exact solutions, including configurations with NUT charge~\cite{Bardoux:2013swa}, acceleration~\cite{Charmousis:2009cm,Astorino:2013xxa}, and rotation~\cite{Astorino:2014mda}. In dimensions higher than four, conventional conformally coupled scalar theories do not admit analogous regular scalar hairy black hole solutions under the standard assumptions~\cite{Xanthopoulos:1992fm,Klimcik:1993cia}, unless additional interactions, such as conformally invariant higher-curvature corrections, are incorporated~\cite{Oliva:2011np,Giribet:2014bva,Chernicoff:2016jsu,Babichev:2023rhn}. Furthermore, the renormalization of these theories has been investigated through a procedure that restores conformal invariance of the bulk action on-shell~\cite{Anastasiou:2022wjq}.

Of particular relevance to the present work is the family of stationary solutions constructed by Anabal\'on and Maeda (AM) \cite{Anabalon:2009qt}, which extends the PD framework to Einstein--Maxwell theory with a cosmological constant and a self-interacting conformally coupled scalar field. This family provides a natural setting for exploring algebraically special geometries with nontrivial scalar configurations. In contrast, Ref.~\cite {Barrientos:2023tqb} constructed accelerating spacetimes endowed with a NUT parameter and a conformally coupled scalar field using Ehlers transformations. The resulting geometries are generically of Petrov type I and therefore lie outside the algebraically special sector described by the PD family. The existence of these solutions, together with recent developments in the parametrization of accelerating type D geometries, motivates investigating their counterparts within the conformally dressed PD family.

In this work, we revisit the AM solution and introduce a parametrization in which the mass, acceleration, and NUT parameter are manifest. In this way, we obtain an accelerating generalization of the Taub--NUT spacetime dressed with a self-interacting, conformally coupled scalar field, which generically belongs to the Petrov type D class. The resulting parametrization allows us to recover several previously known scalar-dressed configurations through appropriate limiting procedures, including the BBMB and MTZ black holes, as well as their accelerating and NUT generalizations. We investigate the geometric properties of the resulting spacetimes, focusing on their horizon structure, scalar field regularity, the presence of Misner strings and conical defects, and the occurrence of closed timelike curves. Furthermore, using a solution-generating conformal mapping, we extend these configurations to theories with a more general scalar self-interaction potential. Finally, we incorporate electric and magnetic fields, thereby obtaining a charged generalization of the accelerating Taub--NUT spacetime dressed with a conformally coupled scalar field.

The remainder of this manuscript is organized as follows. In~\autoref{sec:II}, we introduce the theory under consideration and review the conformally dressed PD solution constructed in Ref.~\cite{Anabalon:2009qt}. Then, in~\autoref{sec:III}, we introduce the parametrization describing accelerating Taub--NUT spacetimes and discuss its limiting configurations. \autoref{sec:IV} studies the geometric properties of the resulting spacetimes. In~\autoref{sec:V}, we extend the solution to theories with (super-)renormalizable scalar self-interactions using the conformal mapping introduced in Ref.~\cite{Ayon-Beato:2015ada}. In~\autoref{sec:VI}, we incorporate electromagnetic fields and discuss the corresponding charged configurations. Finally, in~\autoref{sec:VII}, we summarize our results and discuss possible directions for future research.

\section{Hairy Plebański--Demiański solution}\label{sec:II}
Let us consider four-dimensional Einstein theory with a cosmological constant $\Lambda$ and a self-interacting conformally coupled scalar field with coupling $\lambda$. The dynamics is governed by the following action principle
\begin{equation}\label{action}
\begin{split}
S[g,\Phi]=\int\dd^4x\sqrt{-g}&\left[\frac{R-2\Lambda}{2\kappa}-\frac{1}{2}\nabla_\mu\Phi\nabla^\mu\Phi\right.\\
	&\quad\left.-\frac{1}{12}R\Phi^2-\lambda\Phi^4\right],
\end{split}
\end{equation}
where $\kappa=8\pi G$ is the gravitational constant. The matter sector is conformally invariant, up to boundary terms, under the local Weyl transformations
\begin{equation}
	g_{\mu\nu}\mapsto e^{2\omega} g_{\mu\nu},\qquad \Phi\mapsto e^{-\omega}\Phi,
\end{equation}
where $\omega=\omega(x)$ is an arbitrary local function of the spacetime coordinates. Stationary variations of the action with respect to the metric and the scalar field yield
\begin{subequations}\label{eom}
	\begin{align}
G_{\mu\nu}+\Lambda g_{\mu\nu}&=\kappa T_{\mu\nu},\\
\Box\Phi&=\frac{1}{6}R\Phi+4\lambda\Phi^3,\label{eom-Phi}
	\end{align}
\end{subequations}
respectively, where $G_{\mu\nu}=R_{\mu\nu}-\frac{1}{2}g_{\mu\nu}R$ is the Einstein tensor, and we have defined the energy-momentum tensor associated with the conformally coupled scalar as
\begin{equation}\label{Tmunu}
	\begin{split}
T_{\mu\nu}&=\nabla_\mu\Phi\nabla_\nu\Phi-g_{\mu\nu}\left(\frac{1}{2}\nabla_\sigma\Phi\nabla^\sigma\Phi+\lambda\Phi^4\right)\\
&\quad +\frac{1}{6}\left(g_{\mu\nu}\Box-\nabla_\mu\nabla_\nu+G_{\mu\nu}\right)\Phi^2.
	\end{split}
\end{equation}
Because the matter action is conformally invariant, this symmetry is inherited by the scalar field equation~\eqref{eom-Phi}, which can be recast entirely in terms of geometric quantities constructed from a manifestly conformally invariant auxiliary metric, making its conformal invariance explicit. In this sense, the theory under consideration belongs to the Noetherian class of conformally coupled scalar-tensor theories. Recently, considerable attention has been devoted to the construction of non-Noetherian scalar-tensor theories, characterized by second-order, conformally invariant scalar field equations whose conformal symmetry is not realized at the level of the action~\cite{Fernandes:2021dsb,Ayon-Beato:2023bzp,Ayon-Beato:2026uxb} (see Ref.~\cite{Ayon-Beato:2026c} for a complete classification of such theories in four dimensions).\footnote{See Refs.~\cite{Jackiw:2005su,Ayon-Beato:2023lrn} for the study of its $(1+1)$-dimensional counterpart.} Although exploring these more general theories would be an interesting direction, we focus on the Noetherian sector of conformally coupled scalar fields described by Eq. \eqref{action}.

The field equations \eqref{eom} admit a family of solutions belonging to the PD class, endowed with a nontrivial conformally coupled scalar field found by Anabalón and Maeda  Ref.~\cite{Anabalon:2009qt}. The corresponding line element and scalar field configuration can be written as
\begin{widetext}
\begin{subequations}\label{Anabalon-Maeda}
\begin{align}
\dd \mathrm{s}^{2}&=\frac{1}{(1-qp)^2}\left[(p^2+q^2)\left(\frac{\dd p^2}{X(p)}+\frac{\dd q^2}{Y(q)}\right)+\frac{X(p)}{p^2+q^2}(\dd\tau+q^2\dd\sigma)^2-\frac{Y(q)}{p^2+q^2}(\dd\tau-p^2\dd\sigma)^2\right],\\
\Phi&= \sqrt{\frac{6}{\kappa}}\frac{1-pq}{1+pq},
\end{align}
\end{subequations}
\end{widetext}
where the metric functions are given by
\begin{subequations}\label{Anabalon-Maeda-Functions}
\begin{align}
    X(p)&=a_0+a_2p^2-\left(a_0+a_4+\frac{\Lambda}{3}\right)p^4,\\
    Y(q)&=a_0+a_4-a_2q^2-\left(a_0+\frac{\Lambda}{3}\right)q^4.
\end{align}
\end{subequations}
Here, $a_0$, $a_2$, and $a_4$ are integration constants, while the cosmological constant $\Lambda$ and the conformal self-coupling $\lambda$ are constrained by the relation
\begin{equation}\label{ScalarCoupling}
\Lambda\kappa+36\lambda=0,
\end{equation}
This particular relation between the coupling constants coincides with the condition required for the existence of the MTZ black hole~\cite{Martinez:2002ru,Martinez:2005di} and its generalization with a NUT parameter~\cite{Bardoux:2013swa,Bhattacharya:2013hvm}. The spacetime is stationary and axisymmetric and admits two commuting Killing vectors, namely $\partial_\tau$ and $\partial_\sigma$. In the special case $a_4=0$, the geometry becomes maximally symmetric, with the Riemann tensor given by
\begin{equation}
R^{\mu\nu}_{\lambda\rho} =\frac{2\Lambda}{3}  \delta^{[\mu}_{[\lambda}\delta^{\nu]}_{\rho]}.
\end{equation}
Remarkably, the scalar field remains nontrivial while its energy-momentum tensor vanishes identically, yielding a stealth configuration~\cite{Ayon-Beato:2005yoq,Martinez:2005di,deHaro:2006ymc} on a constant-curvature background. Thus, although the generic solution belongs to the Petrov type D class, this special branch is conformally flat and hence of Petrov type O.

Another interesting branch arises in the static sector, which can be obtained through suitable rescalings of the coordinates and integration constants. Further restricting the parameters recovers either a constant scalar field or the well-known BBMB~\cite{Bocharova:1970,Bekenstein:1974sf} and MTZ~\cite{Martinez:2002ru,Martinez:2005di} black holes, depending on the value of the cosmological constant and the conformal scalar self-interaction potential. Furthermore, the scalar field backreaction allows negative values of $a_4$, which are excluded in the corresponding scalar-free Einstein family. This feature permits accelerating black hole configurations in which an appropriate choice of angular periodicity can remove both conical singularities. The inclusion of Maxwell fields has also been explored~\cite{Anabalon:2009qt}.

These properties highlight the richness of the AM family and motivate its parametrization in terms of physically meaningful quantities, such as mass, acceleration, and NUT charge. Such a parametrization provides a natural framework for uncovering connections between distinct branches of algebraically special spacetimes dressed with conformal scalar fields.

%
\section{The C-metric-NUT dressed with conformal scalar fields}\label{sec:III}
We now proceed to construct an accelerating generalization with a nonvanishing-NUT parameter of the solution given in Eqs.~\eqref{Anabalon-Maeda} and~\eqref{Anabalon-Maeda-Functions}. This construction leads to a parametrization in terms of the mass parameter $m$, the NUT parameter $n$, and the acceleration parameter $\alpha$, while retaining the cosmological constant and the conformal scalar self-interaction potential.

To this end, we first introduce the following redefinition of parameters, assuming $n>0$ and $\alpha\neq 0$,
\begin{subequations}
\begin{align}
b&=\sqrt{m^{2}+n^{2}},\qquad\beta=\frac{b+m}{n}>0.
\end{align}
\label{ParametersRedef}
\end{subequations}
We then perform a coordinate transformation relating the original coordinates of Eq.~\eqref{Anabalon-Maeda} to the new ones through
\begin{subequations}
\begin{align}
p&=\sqrt{\beta}\frac{1+\alpha bx}{1-\alpha bx},&
q&=\frac{1}{\sqrt{\beta}}\frac{r-m-b}{r-m+b},\\
\tau&=\frac{n}{\sqrt{\beta}}t+\frac{n\sqrt{\beta}}{\alpha}\varphi,&
\sigma&=-n\sqrt{\beta}t+\frac{n}{\alpha\sqrt{\beta}}\varphi.
\end{align}
\label{CoordinateRedef}
\end{subequations}
For $n>0$ and $\alpha\neq0$, the transformation is locally invertible wherever $1-\alpha bx\neq0$ and $r-m+b\neq0$. Although the parametrization is initially introduced for $n>0$, the resulting configuration is invariant under the simultaneous transformations $n\mapsto-n$ and $\varphi\mapsto-\varphi$, and therefore also accommodates negative values of the NUT parameter.

Next, we parametrize the integration constants appearing in Eq.~\eqref{Anabalon-Maeda-Functions} as
\begin{align}\label{Cnut-seed-constants}
    a_{0}&=-\frac{\beta}{8nb}\left(1-\alpha^{2}b^{2}\right)^{2},\quad a_{2}=\frac{1+6\alpha^{2}b^{2}+\alpha^{4}b^{4}}{4nb},\nonumber\\
a_{4}&=\frac{\left(1-\alpha^{2}b^{2}\right)^{2}}{4n^{2}}-\frac{\Lambda}{3}.
\end{align}
Substituting the coordinate transformation~\eqref{CoordinateRedef} and the parametrization~\eqref{Cnut-seed-constants} into the original solution~\eqref{Anabalon-Maeda}, we obtain the accelerating Taub--NUT metric dressed with a conformally coupled scalar field,
\begin{subequations}\label{Cnut-all}
\begin{widetext}
\begin{align}
\label{Cnut-metric}
\displaystyle \dd \mathrm{s}^{2}&=\frac{1}{\Omega(r,x)^2}\left\{-\frac{\Delta_r}{\rho^{2}}(A\dd t-2nx\dd\varphi)^{2}+\frac{\Delta_x}{\rho^{2}}[2\alpha n(r-m)\dd t+(r^{2}+n^{2})\dd\varphi]^{2} +\rho^{2}\qty(\frac{\dd r^{2}}{\Delta_r} +\frac{\dd x^{2}}{\Delta_x})\right\},\\
\Phi&=\sqrt{\frac{6}{\kappa}}\frac{\Omega(r,x)b}{r-m-\alpha b^{2}x},
\label{Cnut-scalar}
\end{align}
\end{widetext}
\end{subequations}
where the metric functions are explicitly given by
\begin{subequations}\label{metric-functions}
\begin{align}
    \Omega(r,x)&=1-\alpha(r-m)x,\\
    A(x)&=1+2\alpha mx+\alpha^2b^2 x^2,\\
    \rho(r,x)^2&=A(r^2+n^2)+4\alpha n^2 (r-m)x,\\
    \Delta_{r}(r)&=\left[1-\alpha^{2}(r-m)^{2}\right]\left[(r-m)^{2}-\alpha^{2}b^{4}\right]\nonumber\\
    &\quad-\frac{\Lambda}{3}\left[(r^{2}+n^{2})^{2}+4n^{2}(r-m)^{2}\right],\\
    \Delta_{x}(x)&=\left(1-x^{2}\right)\left(1-\alpha^{4}b^{4}x^{2}\right).
\end{align}
\end{subequations}
The cosmological constant and the conformal scalar self-coupling remain subject to the constraint~\eqref{ScalarCoupling}.
The construction consists of a coordinate transformation and a reparametrization of the seed constants. It preserves the field equations and the generic Petrov type D character on regular coordinate patches. The conformally flat branch $a_{4}=0$ discussed in~\autoref{sec:II} is recovered for $\Lambda=3(1-\alpha^{2}b^{2})^{2}/(4n^{2})$.

Although the mappings defined in Eqs.~\eqref{ParametersRedef} and~\eqref{CoordinateRedef} are singular in the limits $\alpha\to 0$ or $n\to 0$, these limits can be consistently explored at the level of the resulting fields, as discussed in the following subsections.


\subsection{Vanishing-acceleration limit}\label{sec:alpha0}

In the vanishing-acceleration limit, $\alpha\to0$, the metric functions in Eq.~\eqref{metric-functions} reduce to
\begin{align}
    \Omega&=1,\quad A=1,\quad \rho^{2}=r^{2}+n^{2},\quad 
    \Delta_{x}=1-x^{2},\nonumber\\
    \qquad \Delta_{r}&=\!(r-m)^{2}\!-\!\frac{\Lambda}{3}\qty[(r^{2}+n^{2})^{2}\!+\!4n^{2}(r\!-\!m)^{2}
    ],
\end{align}
Introducing the angular coordinate $x=\cos\vartheta$, the solution can be recast into the more familiar form
\begin{subequations}
\begin{align}
    \dd \mathrm{s}^{2}
    &=-f(r)(\dd t-2n\cos\vartheta\dd\varphi)^{2}
    +\frac{\dd r^{2}}{f(r)}\nonumber\\
    &\quad+(r^{2}+n^{2})
    (\dd\vartheta^{2}+\sin^{2}\vartheta\dd\varphi^{2}),\\
    \Phi&=\sqrt{\frac{6}{\kappa}}
    \frac{\sqrt{m^{2}+n^{2}}}{r-m},
\end{align}
\end{subequations}
where
\begin{equation}
    f(r)=
    \qty(1-\frac{4\Lambda n^{2}}{3})
    \frac{(r-m)^{2}}{r^{2}+n^{2}}
    -\frac{\Lambda}{3}(r^{2}+n^{2}).
\end{equation}
The scalar field profile depends only on the radial coordinate. This configuration matches the previously reported solutions in Refs.~\cite{Bardoux:2013swa,Bhattacharya:2013hvm}. The resulting geometry exhibits the standard Lorentzian Taub--NUT fibration over a two-sphere, with the NUT parameter $n$ controlling the twist of the stationary one-form.

In the limit of vanishing cosmological constant, $\Lambda\to0$, the conformal self-coupling $\lambda$ must also vanish, as follows from the constraint in Eq.~\eqref{ScalarCoupling}. In this case, the geometry reduces to the extremal Taub--NUT solution discussed by Brill in Ref.~\cite{PhysRev.133.B845}. Because the horizons are degenerate, the nonstationary Taub region that ordinarily lies between the inner and outer horizons is absent. The scalar field, however, diverges at the degenerate horizon located at $r=m$, in analogy with the behavior of the scalar field in the BBMB solution. Despite this divergence, the metric remains regular at the horizon, provided that $m^{2}+n^{2}\neq0$. On the other hand, when the cosmological constant and the scalar self-interaction are retained while the NUT parameter is set to zero, the solution reduces to the MTZ black hole~\cite{Martinez:2002ru}.

A nonvanishing-NUT parameter introduces global subtleties, most notably the appearance of Misner strings~\cite{Misner:1963fr}. These arise because the one-form defining the fibration $\dd t-2n\cos\vartheta\dd\varphi$ is not globally well defined at the poles of the two-sphere, $\vartheta=0$ and $\vartheta=\pi$. The string singularity can be removed locally from the northern hemisphere by introducing $t_{\rm N}=t-2n\varphi$, or from the southern hemisphere by defining $t_{\rm S}=t+2n\varphi$. However, the two coordinate patches are related by $t_{\rm S}=t_{\rm N}+4n\varphi$. Consequently, the periodicity of the angular coordinate $\varphi$ requires identifying the time coordinate with period $8\pi n$ to obtain a globally consistent fibration without Misner strings. In Lorentzian signature, this identification yields closed timelike curves, reflecting the nontrivial causal structure of Taub--NUT spacetimes (see Ref.~\cite{Tharwat:2026wun} for a recent construction of Taub--NUT geometries without Misner strings).

An alternative approach is to consider the Euclidean continuation of the solution, obtained through the analytic continuation $t\to-i\tau$ and $n\to-in$. The corresponding Euclidean configurations, together with their regularity conditions and geometric properties, have been investigated in detail in Ref.~\cite{Barrientos:2022yoz}, and subsequently extended to accommodate relaxed boundary conditions~\cite{Corral:2025npd}. 

However, in Refs.~\cite{Clement:2015cxa,Clement:2015aka}, the authors argued that geodesic completeness can be preserved even in the presence of Misner strings, since these represent global geometric features rather than local curvature singularities that obstruct geodesic motion. Furthermore, they showed that, although certain regions of the spacetime contain closed timelike curves, no closed causal geodesics exist. Motivated by these results, considerable attention has been devoted in recent years to exploring the physical implications of retaining the Misner strings, particularly in the context of black hole thermodynamics, where their presence leads to modifications of the first law~\cite{Durka:2019ajz,Frodden:2021ces,Bordo:2019slw,BallonBordo:2019vrn,Hennigar:2019ive,Tharwat:2026ipi,Diez:2026qjt,Corral:2026ezo,Frodden:2026yph,Tharwat:2026ipi}.

\subsection{Vanishing-NUT limit}
On the other hand, taking the vanishing-NUT limit, $n\to 0$, in the configuration~\eqref{Cnut-all} eliminates the stationary cross term, yielding a static geometry. For $m>0$, the metric and scalar field reduce to
\begin{subequations}
\begin{align}
\label{charmucmetric}     
\dd \mathrm{s}^{2}&=\frac{1}{\Omega^2}\left(\!-\frac{A\Delta_{r}}{r^{2}}\dd t^{2}\!+\!Ar^2\!\left(\frac{\dd r^2}{\Delta_{r}}\!+\!\frac{\dd x^2}{\Delta_{x}}\right)\!+\!\frac{r^{2}\Delta_{x}}{A}\dd\varphi^{2}\!\right),\\
\Phi&=\sqrt{\frac{6}{\kappa}}\frac{\Omega m}{r-m(1+\alpha mx)},
\end{align}
\end{subequations}
where the metric functions simplify to
\begin{equation}\label{metric-functions-n0}
\begin{aligned}
	\Omega(r,x)&=1-\alpha(r-m)x,\\
    A(x)&=(1+\alpha mx)^2,\\
    \Delta_{x}(x)&=(1-x^{2})(1-\alpha^{4}m^{4}x^{2}),\\
    \Delta_{r}(r)&=\!\qty[1\!-\!\alpha^{2}(r\!-\!m)^{2}]\qty[(r\!-\!m)^{2}\!-\!\alpha^{2}m^{4}]\!-\!\frac{\Lambda}{3}r^{4},
\end{aligned}    
\end{equation}
This configuration describes the static accelerating sector of the solution, with the conformal scalar self-coupling still constrained by Eq.~\eqref{ScalarCoupling}. 
To explicitly establish the connection with the charged C-metric  dressed with a conformally coupled scalar field constructed in Ref.~\cite{Charmousis:2009cm}, we introduce the dimensionless parameter $u=\alpha m$ and the constants
\begin{equation}
    s=1-u^2,
    \qquad
    K=1+u^2+u^4.
\end{equation}
The coordinate transformation
\begin{align}
    R &= \frac{sr}{\sqrt{K}(s+\alpha u r)},
    &
    X &= -\frac{x+u}{1+ux},
    \nonumber\\
    T &= \sqrt{K}t,
    &
    \varphi &= \frac{s}{K}\phi,
\end{align}
together with the reparametrization
\begin{equation}
    \bar{\alpha}=\frac{\alpha\sqrt{K}}{s},
    \qquad
    M=\frac{ms}{\sqrt{K}(1-u+u^2)},
\end{equation}
brings the metric \eqref{charmucmetric} into the form
\begin{align}
\dd \mathrm{s}^{2}=\frac{1}{(1+\bar{\alpha}RX)^2}
\bigg[
    &\!-\frac{F(R)}{R^2}\dd T^2
    \!+\!\frac{R^2}{F(R)}\dd R^2
    \nonumber\\
    &+\frac{R^2}{G(X)}\dd X^2
    \!+\!R^2G(X)\dd \varphi^2
\bigg],
\label{CharmousisMetric}
\end{align}
where, for simplicity, we have relabeled $\phi$ as
$\varphi$ and defined
\begin{align}\label{CharmousisMetricFunctions}
F(R)&=
(1-\bar{\alpha}^2R^2)(R-M)
\left(R-\frac{M}{1+2\bar{\alpha}M}\right)
-\frac{\Lambda}{3}R^4,
\nonumber\\
G(X)&=
(1-X^2)(1+\bar{\alpha}MX)
\left(1+\frac{\bar{\alpha}M}
{1+2\bar{\alpha}M}X\right).
\end{align}

These expressions coincide with the factorized structure
functions of Ref.~\cite{Charmousis:2009cm}.

Furthermore, the conformally coupled scalar field becomes
\begin{equation}
    \Phi=
    \sqrt{\frac{6}{\kappa}}
    \frac{k(1+\bar{\alpha}RX)}
    {R+k(\bar{\alpha}RX-1)},
    \qquad
    k=\frac{M}{1+\bar{\alpha}M}.
\label{CharmousisScalarField}
\end{equation} 





\begin{figure*}[ht]
    \centering
    \includegraphics[
        width=0.70\textwidth
    ]{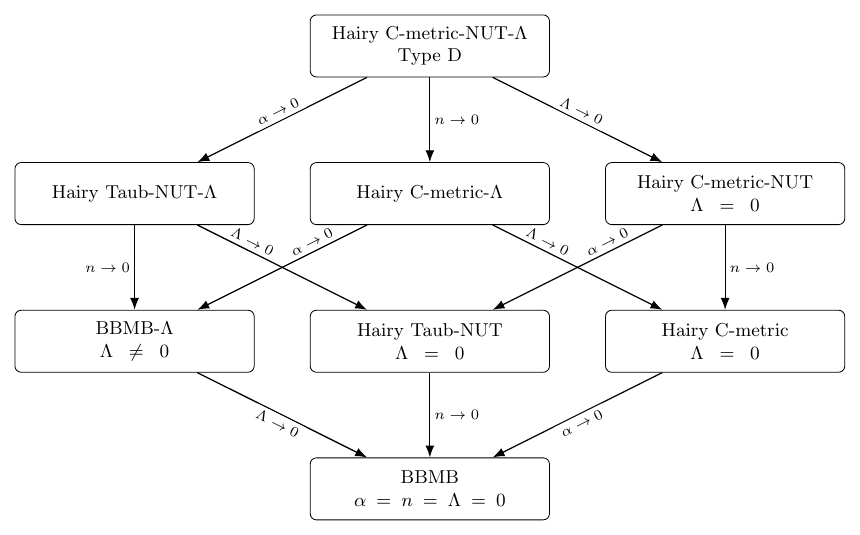}
    \caption{Structure of the new family of Petrov type D solutions dressed with conformal scalar fields and their corresponding limits. While most limiting configurations reproduce previously known solutions, the most general member of the family simultaneously incorporates nonvanishing-acceleration and NUT charge.}
    \label{Diagrama-Arbol}
\end{figure*}

Taking the further limit $\bar\alpha\to0$ restores spherical symmetry. Indeed, introducing $X=\cos\vartheta$, the metric takes the familiar form 
\begin{equation}
    \dd \mathrm{s}^{2}=-f(R)\dd T^{2}+\frac{\dd R^{2}}{f(R)}+R^{2}\qty(\dd\vartheta^{2}+\sin^{2}\vartheta\dd\varphi^{2}),
\end{equation}
where
\begin{equation}
    f(R)=\qty(1-\frac{M}{R})^{2}-\frac{\Lambda}{3}R^{2},\qquad
    \Phi=\sqrt{\frac{6}{\kappa}}\frac{M}{R-M}.
\end{equation}
This configuration coincides with the vanishing-NUT limit of the nonaccelerating solution discussed above. For $\Lambda=0=\lambda$, it reduces to the BBMB black hole~\cite{Bekenstein:1974sf}, whereas for a nonvanishing cosmological constant, it reproduces the spherically symmetric MTZ black hole~\cite{Martinez:2002ru,Martinez:2005di}. The complete hierarchy of solutions obtained from the accelerating Taub--NUT configuration through the various limiting procedures is summarized in \autoref{Diagrama-Arbol}.

\subsection{Rotation in the accelerating NUT sector}
\label{sec:kerr-obstruction}\label{sec:aplus-rotation}
We now examine whether the accelerating Taub--NUT solution admits an independent Kerr parameter. To do so, we consider the full $A^+$ metric~\cite{Astorino:2024bfl,Ovcharenko:2024yyu},
\begin{align}\label{eq:aplus-full}
\mathrm{d}\mathrm{s}^2=\frac{1}{\Omega^2}\bigg[& -\frac{\Delta_r}{\rho^2}(A\mathrm{d}t-B\mathrm{d}\phi)^2+\frac{\Delta_x}{\rho^2}(C\mathrm{d}t+D\mathrm{d}\phi)^2\nonumber\\
&+\rho^2\left(\frac{\mathrm{d}r^2}{\Delta_r}+\frac{\mathrm{d}x^2}{\Delta_x}\right)\bigg],
\end{align}
where $\Omega=1-\alpha rx$, $\rho^2=AD+BC$ and
\begin{align}
 A&=1+\alpha^2(n^2-a^2)x^2,& C&=a(1+\alpha^2r^2)+2\alpha nr ,\nonumber\\
 B&=a(1+x^2)+2nx,& D&=r^2+n^2-a^2.
\end{align}
We work in the neutral theory, leave both structure functions arbitrary and assume $\Phi=\Phi(r,x)$. Unbarred quantities refer to the $A^+$ chart.

\paragraph{\textbf{Accelerating sector.}}
For $\alpha,n>0$, we abbreviate
\begin{equation}
\delta=\alpha^2(n^2-a^2),\qquad \chi=\frac{a}{2n}(1-\delta).
 \label{eq:aplus-vars}
\end{equation}
The trace equation $R=4\Lambda$ reads
\begin{align}\label{eq:aplus-trace}
4\Lambda\rho^2&=-\Omega^2(\partial_r^2\Delta_r+\partial_x^2\Delta_x)-6\alpha\Omega(x\partial_r\Delta_r+r\partial_x\Delta_x)\nonumber\\
&\quad-12\alpha^2(x^2\Delta_r+r^2\Delta_x).
\end{align}
Differentiating three times with respect to either variable shows that both functions are at most quartic. Evaluating the resulting polynomial identity at $\alpha rx=1$ gives
\begin{equation}
\begin{aligned}
\Delta_x(x)&=\sum_{j=0}^4 c_jx^j,\\
\Delta_r(r)&=-\alpha^2r^4\Delta_x\left(\frac{1}{\alpha r}\right)-\frac{\Lambda r^2}{3}\rho^2\left(r,\frac{1}{\alpha r}\right).
\end{aligned}
\label{eq:aplus-quartics}
\end{equation}

On a patch where $\Phi\ne0$, set $U=1/\Phi$. The trace-free Einstein equations become
\begin{equation}
 \left(\frac{6U^3}{\kappa}-U\right)R_{\mu\nu}^{\mathrm{TF}}=2(\nabla_\mu\nabla_\nu U)^{\mathrm{TF}}.
 \label{eq:kerr-tf}
\end{equation}
The Ricci tensor has vanishing $rx$ and $vw$ projections, where $v=D\partial_t-C\partial_\phi$ and $w=B\partial_t+A\partial_\phi$. Hence
\begin{align}
\alpha(1+2\chi x-\delta x^2)U_{,x}
&=(\alpha^2r^2+2\alpha\chi r-\delta)U_{,r},\label{eq:aplus-first}\\
\nabla_r\nabla_x U&=0 . \label{eq:aplus-second}
\end{align}
The first equation gives $U=F(Z)$ with
\begin{equation} Z=\frac{\alpha r-\delta x+\chi(1+\alpha rx)}{\Omega}.
 \label{eq:aplus-z}
\end{equation}
Substituting into Eq.~\eqref{eq:aplus-second} and using $\nabla_r\nabla_x Z=0$ gives $Z_{,r}Z_{,x}\,\mathrm{d}^2F/\mathrm{d}Z^2=0$. Therefore $U=u_0+u_1 Z$.

For a nonconstant scalar with nonvanishing backreaction, the difference of the radial and angular components of Eq.~\eqref{eq:kerr-tf} yields
\begin{equation}
\frac{2(\nabla^x\nabla_x Z-\nabla^r\nabla_r Z)}{R^x{}_x-R^r{}_r}=\frac{1}{u_1}\left(\frac{6U^3}{\kappa}-U\right).
\label{eq:aplus-diagonal}
\end{equation}
The left-hand side must depend only on $Z$. Applying $Z_{,r}\partial_x-Z_{,x}\partial_r$ and comparing powers of $r$ at $x=0$ gives
\begin{equation}
\begin{aligned}
c_3&=-4\delta\chi c_0+(\delta-2\chi^2)c_1+2\chi c_2,\\
c_4&=\delta(\delta-2\chi^2)c_0 +\chi(\delta-\chi^2)c_1+\chi^2c_2 .
\end{aligned}
\label{eq:aplus-even}
\end{equation}
Equation~\eqref{eq:aplus-even} reduces the ratio in Eq.~\eqref{eq:aplus-diagonal} to $Z^3/(\delta+\chi^2)-Z$. Comparing coefficients fixes $u_0=0$ and $u_1^2=\kappa/[6(\delta+\chi^2)]$. We recover the neutral AM branch~\cite{Anabalon:2009qt},
\begin{equation}
\Phi=\pm\sqrt{\frac{6}{\kappa}}\frac{\sqrt{\delta+\chi^2}(1-\alpha rx)}{\alpha r-\delta x+\chi(1+\alpha rx)}.
 \label{eq:aplus-phi}
\end{equation}
Substitution of the scalar field \eqref{eq:aplus-phi} into Eq.~\eqref{eom-Phi}, making use of Eqs.~\eqref{eq:aplus-quartics} and \eqref{eq:aplus-even}, yields
\begin{equation}
(36\lambda+\kappa\Lambda)\Phi^3=0,
\end{equation} thereby recovering the coupling constraint \eqref{ScalarCoupling} for a nontrivial scalar field. Furthermore, for $a\neq0$, an additive denominator of the form $\Omega/\Phi=h(r)+g(x)$ would require $\chi=0$, or equivalently $\alpha^2(n^2-a^2)=1$. In what follows, we retain the mixed term to avoid imposing this additional restriction. 

\paragraph{\textbf{The rotation parameter.}}
Suppose $\Delta_x$ has simple zeros at $x=\pm1$ and is positive between them, with $A(\pm1)\ne0$. Solving Eq.~\eqref{eq:aplus-even} subject to these conditions gives
\begin{equation} \frac{\Delta_x(x)}{\Delta_x(0)}=(1-x^2)\frac{(1+\chi x)^2-(\chi-\delta x)^2}{1-\chi^2}.
 \label{eq:aplus-axes}
\end{equation}
The numerator of the second factor in Eq.~\eqref{eq:aplus-axes} can be factorized as
\begin{equation}
\begin{aligned}
(1\!+\!\chi x)^2\!-\!(\chi\!-\!\delta x)^2\!=\![1\!-\!\chi\!+\!(\chi\!+\!\delta)x][1\!+\!\chi+(\chi\!-\!\delta)x].
\end{aligned}
\end{equation}
Since $\Delta_x$ must remain positive for $-1<x<1$ and possess simple zeros at $x=\pm1$, neither linear factor can vanish in the closed interval $[-1,1]$.
Their endpoint values therefore require
$1-\delta>2|\chi|$, which, using Eq.~\eqref{eq:aplus-vars}, implies
\begin{equation}
|a|<n,\qquad 0<\alpha^2(n^2-a^2)<1.
\end{equation}
In particular, the branch with $\delta=1$ would yield $\Delta_x=\Delta_x(0)(1-x^2)^2$, for which both angular endpoints become double roots. Defining $m$ by the linear coefficient in this chart, we find
\begin{equation}
 \alpha m\equiv-\left.\frac12\partial_x\ln\Delta_x\right|_{x=0}=-\frac{\chi(1+\delta)}{1-\chi^2}.
 \label{eq:aplus-mass}
\end{equation}
For $\alpha,n>0$, Eq.~\eqref{eq:aplus-mass} implies that a positive mass parameter requires $a<0$ in the adopted coordinate conventions. On the branch continuously connected to the nonaccelerating solution, this equation determines $a$ locally in terms of $m$, $n$, and $\alpha$. In particular, taking the limit $\alpha\to0$ at fixed $m$ and $n$, we obtain
\begin{equation}
a=-2\alpha mn+\mathcal O(\alpha^3),\quad \Phi\ \longrightarrow\ \pm\sqrt{\frac{6}{\kappa}}\frac{\sqrt{m^2+n^2}}{r-m}.
 \label{eq:aplus-expansion}
\end{equation}
This limit recovers the scalar profile of the nonaccelerating Taub--NUT solution discussed in \autoref{sec:alpha0}. Notice that the rotation parameter must vanish along with the acceleration on this branch.

The restriction $|a|<n$ guarantees that $B(x)$ possesses a unique root in the interval $(-1,1)$, given by
\begin{equation}
\eta=-\frac{a}{n+\sqrt{n^2-a^2}}.
\end{equation}
Since $C(r)=B(\alpha r)$, the constant and quadratic terms in both functions can be simultaneously removed by the fractional coordinate transformation
\begin{equation}
\bar x=\frac{x-\eta}{1-\eta x},\qquad \bar\alpha(\bar r-\bar m)=\frac{\alpha r-\eta}{1-\eta\alpha r}.
 \label{eq:aplus-map}
\end{equation}
The barred quantities in the C-metric--NUT solution given earlier are fixed by
\begin{equation}
\begin{aligned} \frac{\bar\alpha}{\alpha}&=\frac{\sqrt{\Delta_x(\eta)}}{A(\eta)},& \bar\alpha\bar m&=\frac{\eta(1+\delta)}{A(\eta)},\\
\bar\alpha\bar n&=\frac{\sqrt{\delta}(1-\eta^2)}{A(\eta)},& \bar t&=\frac{\sqrt{\Delta_x(\eta)}}{1-\eta^2}t,\\
\bar\varphi&=\frac{\bar\alpha}{\alpha}\frac{\sqrt{\Delta_x(\eta)}}{1-\eta^2}\phi .
\end{aligned}
\label{eq:aplus-identification}
\end{equation}
Direct substitution recovers both the metric and the
scalar field given in Eq.~\eqref{Cnut-all}, with the corresponding
rescaling of the azimuthal period. Furthermore, defining
$\bar b^2=\bar m^2+\bar n^2$, the parameter
redefinitions \eqref{eq:aplus-mass} yield
\begin{equation}
    \bar\alpha^2\bar b^2
    =\frac{\delta+\eta^2}{1+\delta\eta^2}.
\end{equation}
Since $0<\delta<1$ and $|\eta|<1$, it follows that
\begin{equation}
    1-\bar\alpha^2\bar b^2
    =\frac{(1-\delta)(1-\eta^2)}
    {1+\delta\eta^2}>0.
\end{equation}
Thus, the angular conditions imposed in the original $A^{+}$ coordinates automatically reproduce the parameter range $0<\bar\alpha\bar b<1$ considered in \autoref{sec:IV}. We therefore conclude that the parameter $a$ does not introduce an independent Kerr rotation parameter within this sector of the conformally
dressed PD family.

\paragraph{\textbf{Obstruction to a Kerr-like extension.}}
At $n=0$ with $\alpha a\ne0$, the same projections give $\Phi=\pm\sqrt{6/\kappa}(1-\alpha rx)/(1+\alpha rx)$ on the backreacting branch. Both structure functions are even, so the mass coefficient vanishes.

We now set $\alpha=0$ directly in Eq.~\eqref{eq:aplus-full}, keeping $a\ne0$ and allowing arbitrary $\Lambda$ and $\lambda$. The Carter form~\cite{Carter:1968ks} has $\rho^2=r^2+(n+ax)^2$. The mixed projections give $arU_{,r}=(n+ax)U_{,x}$ and $\nabla_r\nabla_xU=0$, whence
\begin{equation}
U=u_0+u_1r(n+ax).
\label{eq:kerr-profile}
\end{equation}
The trace equation separates as
\begin{equation}
\begin{aligned}
\Delta_r&=p_0+p_1r+\epsilon r^2-\frac{\Lambda}{3}r^4,\\
a^2\Delta_x&=q_0\!+\!q_1(n+ax)\!-\!\epsilon(n+ax)^2\!-\!\frac{\Lambda}{3}(n+ax)^4 .
\end{aligned}
\label{eq:kerr-polynomials}
\end{equation}
Multiplying the scalar equation by $\rho^2 U^3$ and equating the coefficients of $rx^2$ and $r^2x$ gives
\begin{equation}
a^2p_1u_1^2=0,\qquad aq_1u_1^2=0 .
\label{eq:kerr-obstruction}
\end{equation}
For $p_1=-2m\ne0$, the scalar is therefore constant. If $u_1\ne0$, the remaining coefficients require $p_0=q_0$ and $q_0u_1^2=\Lambda u_0^2/3+2\lambda$. The geometry then has constant curvature, and the scalar is stealth. The obstruction holds for both Kerr and Kerr--NUT at every $a\ne0$ within this ansatz.

Bhattacharya and Maeda~\cite{Bhattacharya:2013hvm} found a breakdown of their separable slow-rotation expansion at $r=2m$. More general stationary metrics remain possible. For $\Lambda=\lambda=0$, Astorino~\cite{Astorino:2014mda} obtained rotating solutions with a BBMB static limit using the Hoenselaers--Kinnersley--Xanthopoulos transformations~\cite{Hoenselaers:1979mk} in the minimally coupled frame, followed by the Bekenstein map~\cite{Bekenstein:1974sf}. The Belinski--Zakharov inverse scattering method~\cite{Belinsky:1971nt, Belinsky:1979mh} offers another route, since the scalar leaves the vacuum Ernst equation unchanged in that frame. A rotating BBMB extension requires metric freedom beyond the two structure functions in Eq.~\eqref{eq:aplus-full}.

The rotating BBMB configurations obtained by Astorino~\cite{Astorino:2014mda} lie outside the canonical Carter family. Indeed, the off-shell Carter metric is algebraically special, irrespective of the particular choice of its structure functions~\cite{Frolov:2017kze}. A direct evaluation of the Weyl invariants reveals that both rotating BBMB branches are generically of Petrov type I, recovering type D in the static limit. Since the Petrov classification is preserved under coordinate transformations and regular conformal rescalings, neither branch can be brought into the canonical Carter form. This provides an independent geometric explanation of how these configurations evade the obstruction derived above.
\section{Geometric properties of the hairy C-metric NUT}\label{sec:IV}
\subsection{Horizons}
To analyze the horizon structure of the accelerating Taub--NUT spacetime dressed with a conformally coupled scalar field, we restrict our attention to $n>0$, $\alpha>0$, and the parameter range
\begin{equation}
    0<\alpha b<1,\qquad b=\sqrt{m^{2}+n^{2}}.
\end{equation}
Under these assumptions, the angular function
\begin{equation}
    \Delta_{x}=(1-x^{2})(1-\alpha^{4}b^{4}x^{2})>0
\end{equation}
is strictly positive for $-1<x<1$. The endpoints $x=\pm1$ correspond to the two symmetry axes, while the remaining roots, $x=\pm(\alpha^{2}b^{2})^{-1}$, lie outside this interval.

The spacetime admits the commuting Killing vectors $\partial_{t}$ and $\partial_{\varphi}$, whose metric components satisfy
\begin{equation}
    g_{tt}g_{\varphi\varphi}-g_{t\varphi}^{2}=-\frac{\Delta_{r}\Delta_{x}}{\Omega^{4}}.
\end{equation}
Since $\Delta_x>0$ throughout the angular interior, the sign of $\Delta_r$ determines the signature of the two-dimensional Killing block. For $\Delta_{r}>0$, the Killing orbits have Lorentzian signature and the geometry is locally stationary, although $\partial_{t}$ need not be timelike everywhere. Conversely, when $\Delta_{r}<0$, the Killing block becomes positive definite, and $r$ is timelike. Nevertheless, the full spacetime retains its Lorentzian signature in both regions.

For $\Lambda=0$, the horizon structure follows directly from the factorization of the metric component
\begin{equation}
    \Delta_{r}=\qty[1-\alpha^{2}(r-m)^{2}]\qty[(r-m)^{2}-\alpha^{2}b^{4}].
\end{equation}
The four roots are
\begin{equation}
r_{\mathrm{A}}^{\pm}=m\pm\frac{1}{\alpha},\qquad r_{\mathrm{H}}^{\pm}=m\pm\alpha b^2.
\end{equation}
The condition $0<\alpha b<1$ implies the ordering
\begin{equation}
r_{\mathrm{A}}^-<r_{\mathrm{H}}^-<r_{\mathrm{H}}^+<r_{\mathrm{A}}^+.
\end{equation}
The pair $r^{\pm}_{\rm{A}}$ corresponds to the accelerating horizons. The locally stationary regions are
\begin{align}
    r_{\rm{A}}^{-}<r<r_{\rm{H}}^{-},\qquad r_{\rm{H}}^{+}<r<r_{\rm{A}}^{+},
\end{align}
whereas $\Delta_{r}<0$ in the three complementary open intervals.

In addition, the regularity of the scalar field imposes a separate restriction. The field diverges on the surface
\begin{equation}
r=m+\alpha b^{2}x,
\end{equation}
where its numerator is nonzero since $\Omega=1-\alpha^{2}b^{2}x^{2}>0$.  For $\Lambda=0$, this surface lies between $r_{\rm{H}}^{-}$ and $r_{\rm{H}}^{+}$ in the angular interior and meets these horizons at $x=-1$ and $x=+1$, respectively.

For $\Lambda\neq0$, the radial equation is generically quartic but can be reduced to two quadratic equations. Introducing 
\begin{equation}
H=\alpha^{2}+\frac{\Lambda}{3},\quad C=(1+\alpha^{2}b^{2})^{2}-\frac{4\Lambda b^{2}}{3},\quad z=r-m,
\end{equation}
we can express the radial function as
\begin{align}
\Delta_{r}&=-H(z^{4}+b^{4})-\frac{4\Lambda m}{3}(z^{3}+b^{2}z)\nonumber\\
&\quad +(1+\alpha^{4}b^{4}-2\Lambda b^{2})z^{2}.
\end{align}
If $H\neq0$, then  $\Delta_{r}(z=0)=-Hb^{4}\neq0$. We then divide by  $z^{2}$ and set $u=z+b^2/z$. The horizon equation becomes
\begin{equation}
Hu^{2}+\frac{4\Lambda m}{3}u-C=0,
\end{equation}
with solutions
\begin{equation}
u_{\pm}=\frac{-2\Lambda m/3\pm\sqrt{\mathcal{D}}}{H},\qquad \mathcal{D}=\frac{4\Lambda^{2}m^{2}}{9}+HC.
\end{equation}
Solving $z^{2}-u_{\pm}z+b^{2}=0$ then gives the four algebraic roots 
\begin{align}
r_{\rm{roots}}=m+\frac{1}{2}\qty[u_{\pm}\pm\sqrt{u^{2}_{\pm}-4b^{2}}].
\end{align}
For each choice of $u_{\pm}$, both signs in front of the square root are taken. Real roots require $\mathcal{D}\geq 0$ and $|u_{\pm}|\geq 2b$ for the corresponding branch. For $\mathcal{D}>0$, a branch with $|u_{\pm}|>2b$ yields two distinct real roots, while $u_{\pm}=\pm 2b$ gives a double root at $r=m\pm b$. The condition $\mathcal{D}=0$ also produces repeated roots whenever the resulting radial roots are real. These algebraic conditions determine the horizons.

For the case $H=0$, or $\Lambda=-3\alpha^{2}$, we have that 
\begin{equation}
\Delta_{r}=z\qty[4\alpha^{2}mz^{2}+(1+6\alpha^{2}b^{2}+\alpha^{4}b^{4})z+4\alpha^{2}mb^{2}].
\end{equation}
For $m\neq0$, $r=m$ is a simple root, and the remaining roots follow from the quadratic factor. For $m=0$, $r=0$ is the only finite root and is double. In either case, the scalar diverges at $x=0$ on $r=m$.
\subsection{Singularities and closed timelike curves}
As in the nonaccelerating limit discussed in \autoref{sec:alpha0}, the NUT parameter gives rise to a Misner string~\cite{Misner:1963fr}. For $n\neq0$, the two axes correspond to different Killing directions. To identify them, let us consider $\eta_{c}=\partial_{t}+c\partial_{\varphi}$, with $c$ a real constant. Since $\Delta_{x}(x=\pm1)=0$, the axial limits of its squared norm are
\begin{equation}
\label{axialNorm}
\lim_{x\to\pm1}\eta^{2}_{c}=-\left.\frac{\Delta_{r}}{\Omega^{2}\rho^{2}}\right|_{x=\pm1}\qty(A_{\pm}\mp 2nc)^{2},
\end{equation}
where $A_{\pm}=A(x=\pm1)=1\pm 2\alpha m+\alpha^{2}b^{2}$. Far from the horizons and conformal infinity, the degenerating directions are therefore $\eta_{c_{\pm}}$, with $c_{\pm}=\pm\frac{A_{\pm}}{2n}$. Then, the corresponding local time coordinates are
\begin{equation}
    t_{\rm{N}}=t-\frac{2n}{A_{+}}\varphi,\qquad t_{\rm{S}}=t+\frac{2n}{A_{-}}\varphi.
\end{equation}
Using $t_{\rm{N}}$ as the local time coordinate removes the Misner string at the north axis, while using $t_{\rm{S}}$ removes it at the south axis. For nonperiodic time, no single shift removes the string at both axes. The distinction between locally adapted axial coordinates and global identifications is also central to the vacuum analysis of Ref.~\cite{Hong:2026wjm}. In particular, removing a Misner string in one local patch does not establish global regularity or eliminate all closed timelike curves.

The choice of identification also determines whether the azimuthal circles are timelike. Under the original identification $\varphi\simeq \varphi+\Delta\varphi$ at fixed $t$, these circles are closed, and their squared norm is $g_{\varphi\varphi}$. The metric gives
\begin{align}
\lim_{x\to\pm1}g_{\varphi\varphi}=-\left.\frac{4n^{2}\Delta_{r}}{\Omega^{2}\rho^{2}}\right|_{x=\pm1}.
\end{align}
For a nonzero NUT parameter, this limit is negative wherever $\Delta_{r}>0$ and $\Omega\neq0$. Azimuthal circles sufficiently close to either axis are therefore closed timelike curves (CTCs) in the locally stationary regions.

If the azimuthal identification is instead imposed at fixed $t_{\rm{N}}$, the closed azimuthal orbits are generated by $\eta_{c_{+}}$. Its squared norm is positive sufficiently close to the north axis and tends to zero on the axis. Thus the identification that removes the Misner string at the north axis also removes the azimuthal CTCs in its vicinity. The same holds at the south axis when $\varphi$ is identified at fixed $t_{\rm{S}}$.

We next examine the conical defects in the corresponding local Misner patches. At fixed $t_{\rm N}$ or $t_{\rm S}$, the azimuthal metric coefficient reads
\begin{equation}
g_{\varphi\varphi}^{(\pm)} =g_{\varphi\varphi} +\frac{2}{c_{\pm}}g_{t\varphi} +\frac{1}{c_{\pm}^{2}}g_{tt}.
\end{equation}
At fixed $r$, the proper distance to either axis is given by
\begin{equation}
\mathcal{R}_{\pm}(x)=\qty|\int_{\pm1}^{x}\sqrt{g_{xx}(r,x')}\dd x'|.
\end{equation}
Since $\Delta_x$ has simple zeros at $x=\pm1$, we obtain $\mathcal{R}_{\pm}\sim(1-x^{2})\sqrt{g_{xx}}$
near the corresponding axis. The conical deficits are therefore given by
\begin{equation}
\begin{aligned}
\delta_{\pm} =2\pi\!-\!\lim_{x\to\pm1}\frac{\Delta\varphi\sqrt{g_{\varphi\varphi}^{(\pm)}}}{\mathcal{R}_{\pm}(x)}=2\pi\!-\!\frac{\Delta\varphi(1-\alpha^{4}b^{4})}{A_{\pm}},
\end{aligned}
\end{equation}
where negative values correspond to conical excesses.
Local conical regularity at either axis thus requires
the azimuthal period
\begin{equation}
\Delta\varphi_{\pm}
=\frac{2\pi A_{\pm}}{1-\alpha^{4}b^{4}}.
\end{equation}
To account simultaneously for the angular periodicity
and the choice of local time coordinate, we introduce
a positive angular normalization $\mathcal{C}$ and a
constant time-shift parameter $\zeta$ through
\begin{equation}
\varphi=\mathcal{C}\phi,\qquad
t=T+\zeta\mathcal{C}\phi,\qquad
\phi\sim\phi+2\pi,
\end{equation}
with the identification understood at fixed $T$. The metric then takes the form
\begin{widetext}
\begin{equation}
\begin{aligned}
\dd \mathrm{s}^{2}=\!\frac{1}{\Omega^{2}}\Bigg\{\!
-\frac{\Delta_{r}}{\rho^{2}}\qty[\!A\dd T+\mathcal{C}(\zeta A-2nx)\dd\phi]^{2}\!+\!\frac{\Delta_{x}}{\rho^{2}}\qty[2\alpha n(r-m)\dd T\!+\!\mathcal{C}(r^{2}+n^{2}+2\alpha n(r-m)\zeta)\dd\phi]^{2}\!+\rho^{2}\qty(\frac{\dd r^{2}}{\Delta_{r}}+\frac{\dd x^{2}}{\Delta_{x}})\Bigg\}.
        \end{aligned}
    \end{equation}
\end{widetext}
The scalar field is unchanged. The choices
\begin{equation}
\zeta_{\pm}=\pm\frac{2n}{A_{\pm}},\qquad\mathcal{C}_{\pm}=\frac{A_{\pm}}{1-\alpha^{4}b^{4}}
\end{equation}
remove the Misner string and the conical defect locally at the north or south axis, respectively.

Choosing the azimuthal period that regularizes either axis
leaves a conical parameter on the opposite axis given by
\begin{equation}
\left.\delta_{\mp}\right|_{\mathcal{C}=\mathcal{C}_{\pm}}=\mp\frac{8\pi\alpha m}{A_{\mp}}.
\end{equation}
These conical parameters are evaluated in the respective local Misner patches. Their simultaneous vanishing does not remove the global Misner obstruction for nonperiodic time when $n\neq 0$.
\section{The (super-)renormalizable conformal mapping}\label{sec:V}
In Ref. \cite{Ayon-Beato:2015ada}, the authors developed a solution-generating method that constructs new configurations from known solutions of the theory defined by Eq. \eqref{action}. Using a one-parameter family of conformal transformations acting simultaneously on the metric and the scalar field, the original theory is mapped to a related one supplemented by a super-renormalizable scalar potential. For instance, starting with the MTZ black hole~\cite{Martinez:2002ru, Martinez:2005di} as a seed solution, this procedure reproduces the family of solutions obtained by Anabal\'on and Cisterna in Ref. \cite{Anabalon:2012tu}, including regular black holes, wormholes, and bouncing cosmologies. These transformations thus provide a systematic mechanism to enrich the solution space and uncover geometries with distinct physical properties. Moreover, this approach has also been applied to configurations carrying a nonvanishing-NUT parameter~\cite{Bardoux:2013swa, Bhattacharya:2013hvm}, further broadening the spectrum of admissible solutions \cite{Barrientos:2022avi}. This solution-generating technique also applies in the presence of Maxwell \cite{Ayon-Beato:2015ada}, ModMax \cite{Ayon-Beato:2024vph}, and Yang--Mills \cite{Aviles:2026fsf} fields, since their respective actions are conformally invariant in four dimensions.

The central idea is to simultaneously transform the fields and coupling constants of the original theory in such a way that the resulting action is proportional to the original one, namely,
\begin{equation}\label{Sbar-S}\bar{S}[\bar{g}_{\mu\nu},\bar{\Phi}]=(1-\xi^2)S[g_{\mu\nu},\Phi],
\end{equation}
where $\xi$ is the parameter controlling the transformation, restricted to $|\xi|<1$ to preserve the overall sign of the action. However, the behavior of the effective gravitational coupling depends on the scalar field configuration. Consequently, solutions of the original field equations~\eqref{eom}, obtained by requiring the action on the right-hand side of Eq.~\eqref{Sbar-S} to be stationary, map directly to solutions of the field equations derived from the transformed action on the left-hand side. The equations of motion of the resulting theory take the form
\begin{subequations}
\begin{align}
\bar{G}_{\mu\nu}+\bar{\Lambda}\bar{g}_{\mu\nu}&=\kappa \bar{T}_{\mu\nu},\\
\bar{\Box}\bar{\Phi}&=\frac{1}{6}\bar{R}\bar{\Phi}+\dv{V(\bar \Phi)}{\bar\Phi},
\end{align}
\end{subequations}
where the energy-momentum tensor is given by
\begin{align}
\bar{T}_{\mu\nu}&=\bar\nabla_\mu\bar\Phi\bar\nabla_\nu\bar\Phi-\bar g_{\mu\nu}\left(\frac{1}{2}\bar\nabla_\rho\bar\Phi\bar\nabla^\rho\bar\Phi+V(\bar\Phi)\right)\nonumber\\
&\quad+\frac{1}{6}\left(\bar g_{\mu\nu}\bar\Box-\bar\nabla_\mu\bar\nabla_\nu+\bar G_{\mu\nu}\right)\bar\Phi^2,
\end{align}
The scalar self-interaction is described by a super-renormalizable potential of the form
\begin{equation}
V(\bar\Phi)=\alpha_1\bar\Phi+\alpha_2\bar\Phi^2+\alpha_3\bar\Phi^3+\alpha_4\bar\Phi^4,
\end{equation}
whose coupling constants are determined by the original parameters and the deformation parameter $\xi$ according to
\begin{align}
\alpha_1&=-\frac{2\sqrt{6}}{3}\frac{\xi(\kappa\Lambda+36\xi^2\lambda)}{\kappa^{3/2}(1-\xi^2)^3},\quad \alpha_2=\frac{\xi^2(\kappa\Lambda+36\lambda)}{\kappa(1-\xi^2)^3},\nonumber\\
\alpha_3&=-\frac{\sqrt{6}}{9}\frac{\xi(\xi^2\kappa\Lambda+36\lambda)}{\kappa^{1/2}(1-\xi^2)^3},\quad\alpha_4=\frac{1}{36}\frac{\xi^4\kappa\Lambda+36\lambda}{(1-\xi^2)^3}.
\end{align}
Finally, the transformed cosmological constant is related to the original cosmological constant, the quartic scalar self-coupling, and the deformation parameter through
\begin{equation}
\bar{\Lambda}=\frac{\kappa\Lambda+36\xi^4\lambda}{\kappa(1-\xi^2)^3}.
\end{equation}
The metric and scalar field transform as
\begin{align}
\bar{g}_{\mu\nu}=\qty(1+\xi\sqrt{\frac{\kappa}{6}}\Phi)^{2}g_{\mu\nu},\qquad
\bar{\Phi}=\frac{\Phi+\xi\sqrt{\frac{6}{\kappa}}}{1+\xi\sqrt{\frac{\kappa}{6}}\Phi}.
\end{align}
\begin{widetext}
Applying this map to Eq.~\eqref{Cnut-all} gives the following configuration
\begin{subequations}
\begin{align}
\label{SuperCNUTmetric}
\dd\bar{\mathrm{s}}^2&= \left[\frac{r-m-\alpha b^2x+\xi b\Omega}{\Omega(r-m-\alpha b^2x)}\right]^2\qty[-\frac{\Delta_r}{\rho^{2}}(A\dd t-2nx\dd\varphi)^{2}+\frac{\Delta_x}{\rho^{2}}(2\alpha nz\dd t+(r^{2}+n^{2})\dd\varphi)^{2} +\rho^{2}\qty(\frac{\dd r^{2}}{\Delta_r} +\frac{\dd x^{2}}{\Delta_x})] ,\\
\bar\Phi&= \sqrt{\frac{6}{\kappa}}\frac{b\Omega +\xi[r-m-\alpha b^2x]}{r-m-\alpha b^2x+\xi b\Omega},
\label{SuperCNUTscalar}
\end{align}
\end{subequations}
\end{widetext}
where the metric functions are those defined in Eq.~\eqref{metric-functions}, while the cosmological constant and the original conformal scalar self-coupling remain subject to the constraint~\eqref{ScalarCoupling}. In the limit $\xi\to0$, the (super-)renormalizable mapping reduces to the identity, and the original accelerating Taub--NUT configuration~\eqref{Cnut-all} is smoothly recovered.

An interesting feature of the transformed configuration concerns the effective gravitational coupling. Owing to the nonminimal coupling of the scalar field, the coefficient multiplying the Ricci scalar in the action is proportional to
\begin{equation}
\begin{aligned}
1-\frac{\kappa}{6}\bar\Phi^2
=\frac{(1-\xi^2)[(r-m)^2-b^2]}
{(r-m-\alpha b^2x+\xi b\Omega)^2}(1-\alpha^2b^2x^2).
\end{aligned}
\end{equation}
For $0<\alpha b<1$, this coefficient vanishes at $r=m\pm b$, independently of the deformation parameter $\xi$. In particular, on the positive-scalar branch, the surface $r=m+b$ separates regions with opposite signs of the effective gravitational coupling. The conformal factor remains finite and nonvanishing at this surface, where $\bar\Phi=\sqrt{6/\kappa}$. A similar behavior occurs in the nonaccelerating
configurations studied in Ref.~\cite{Anabalon:2012tu}.

Some special limits of the transformed solution are worth examining. In particular, when the acceleration parameter vanishes, $\alpha\to0$, the configuration reduces to a conformally rescaled Taub--NUT spacetime,
\begin{widetext}
\begin{subequations}\label{SR-TN}
\begin{align}
\dd\bar{\mathrm{s}}^2&=\left(1+\frac{\xi\sqrt{m^2+n^2}}{r-m}\right)^2\left[-f(r)(\dd t-2n\cos\vartheta\dd\varphi)^2+\frac{\dd r^2}{f(r)}+(r^2+n^2)\qty(\dd\vartheta^2+\sin^2\vartheta\dd\varphi^2)\right],\\
\bar\Phi&=\sqrt{\frac{6}{\kappa}}    \frac{\sqrt{m^2+n^2}+\xi(r-m)}{r-m+\xi\sqrt{m^2+n^2}},
\end{align}
\end{subequations}
\end{widetext}
where
\begin{equation}
f(r)=\left(1-\frac{4\Lambda n^2}{3}\right)\frac{(r-m)^2}{r^2+n^2}-\frac{\Lambda}{3}(r^2+n^2).
\end{equation}
This configuration corresponds to the electrically neutral, spherical-base sector of the (super-)renormalizably dressed Taub--NUT family constructed in Ref.~\cite{Barrientos:2022avi}. Although the acceleration vanishes, the geometry remains stationary for $n\neq0$ and retains the characteristic Taub--NUT fibration. The parameter $\xi$ controls the conformal deformation and the associated scalar self-interactions, while the limit $\xi\to0$ recovers the original Taub--NUT solution with a conformally coupled scalar field~\cite{Bardoux:2013swa,Bhattacharya:2013hvm}.

Depending on the cosmological constant and the remaining parameters, this solution admits different geometric interpretations. For a positive cosmological constant, suitable parameter choices yield curvature-regular black holes with event and cosmological horizons, wormholes, and bouncing cosmologies. In particular, varying the mass parameter can produce de Sitter black bounce transitions from a regular black hole to a bouncing cosmology connecting two asymptotically locally de Sitter regions with different curvature scales. Intermediate configurations may feature a wormhole throat or a cosmological bounce together with a cosmological horizon. For a negative cosmological constant, suitable branches instead describe horizonless wormholes connecting two asymptotically locally anti-de Sitter regions. These possibilities arise because the conformal factor introduces an additional asymptotic end, thereby modifying the global structure of the seed spacetime. Their realization requires appropriate parameter restrictions, and curvature regularity does not remove the subtleties associated with Misner strings and closed timelike curves in the spherical NUT geometry. We refer the reader to Ref.~\cite{Barrientos:2022avi} for a detailed classification and the corresponding parameter restrictions.

On the other hand, in the vanishing-NUT limit $n\to0$, the stationary cross term disappears, and the transformed configuration reduces to a static accelerating spacetime dressed with a (super-)renormalizable self-interacting scalar field. For $m>0$, we apply the conformal map in the coordinates $(T,R,X,\varphi)$ in \eqref{CharmousisMetric}. The transformed metric and scalar field are
\begin{align}
\label{cnut-map-cmetric-coordinates}
\mathrm{d}\bar{\mathrm{s}}^{2}&=\frac{R^{2}}{(1+\bar{\alpha}RX)^{2}}\qty(1+\frac{\xi k(1+\bar{\alpha}RX)}{R+k(\bar{\alpha}RX-1)})^{2}\nonumber\\
&\quad\times\qty[-\frac{F(R)}{R^{4}}\mathrm{d}T^{2}+\frac{\mathrm{d}R^{2}}{F(R)}+\frac{\mathrm{d}X^{2}}{G(X)}+G(X)\mathrm{d}\varphi^{2}],\nonumber\\
    \bar{\Phi}
 &=\sqrt{\frac{6}{\kappa}}
\frac{\xi R+k\big[1-\xi+(1+\xi)\bar{\alpha}RX\big]}{R+k\big[\xi-1+(1+\xi)\bar{\alpha}RX\big]},
\end{align}
where the metric functions are given in Eq. \eqref{CharmousisMetricFunctions}. 
Taking the additional limit $\bar{\alpha}\to0$ restores spherical symmetry and recovers the Anabalón--Cisterna configuration~\cite{Anabalon:2012tu}, obtained by applying the same solution-generating technique to the MTZ black hole~\cite{Ayon-Beato:2015ada}.

The conformal map changes the asymptotic structure of the original accelerating solution~\cite{Charmousis:2009cm}. Introducing the reciprocal coordinate $Y=-1/(\bar{\alpha} R)$ the conformal infinities lie at $Y=X$ and $Y=-X-1/(\bar{\alpha} k)$, respectively. For $0<\xi<1$ and $0<\bar{\alpha}M<1$, we consider the component between them,
\begin{equation}
    -1<X<1,\qquad -X-\frac{1}{\bar{\alpha} k}<Y<X.
\end{equation}
On the other hand, the scalar field approaches $\xi\sqrt{6/\kappa}$ at the original infinity and $\sqrt{6/\kappa}/\xi$ at the second.

\begin{figure}[h]
    \centering
\includegraphics[width=\columnwidth]{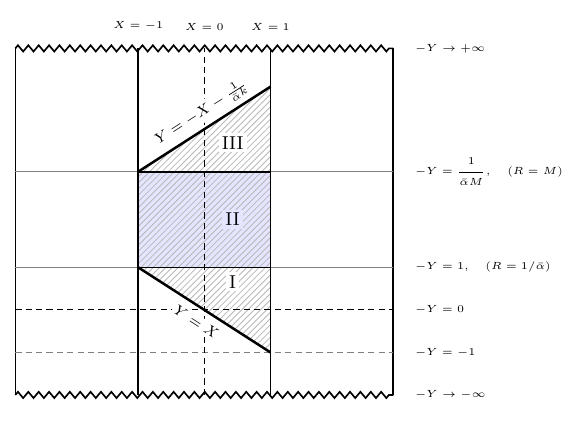}
    \caption{Coordinate domains of the transformed C-metric in the $(X,-Y)$ plane for $\Lambda=0$. The hatched strip lies between the two null infinities. The Killing horizons at $R=M$ and $R=1/\bar{\alpha}$ separate the static region II from the dynamical regions I and III.}
    \label{cnut-map-cmetric-domains}
\end{figure}
\autoref{cnut-map-cmetric-domains} shows how the two ends are joined for $\Lambda=0$. The conformal factor is regular at the horizons $R=M$ and $R=1/\bar{\alpha}$ in the strip interior, so they still bound a static region. Beyond either horizon, $Y$ becomes timelike, and the corresponding end is null. The metric extends smoothly across $Y=0$ wherever this line lies between the two conformal boundaries.

In the reciprocal coordinate the radial function satisfies $F(R)/R^{4}=-\bar{\alpha}^{2}G(Y)-\Lambda/3$, where $G(Y)$ is the polynomial defined in Eq.~\eqref{CharmousisMetricFunctions} evaluated at $Y$. The geometry is static wherever this expression is positive.

For $\Lambda>0$, both conformal boundaries are spacelike. At fixed $M$ and $\bar{\alpha}$, increasing $\Lambda$ narrows the static region until the two Killing horizons merge at $R=2k$. This occurs at the critical value
\begin{equation}
\Lambda_{\rm{crit}}=\frac{3(1-4\bar{\alpha}^{2}k^{2})^{2}}{16k^{2}(1-\bar{\alpha}^{2}k^{2})}.
    \label{LambCritic}
\end{equation}
For $\Lambda>\Lambda_{\rm{crit}}$, $Y$ is timelike throughout the strip. At fixed $X$, the azimuthal circumference contracts from one de Sitter end to a finite, nonzero minimum and then re-expands towards the other.

For $\Lambda<0$, both conformal boundaries are timelike, and the static region widens as $\Lambda$ decreases. The entire strip is static and horizonless when
\begin{equation}
    \Lambda<-\frac{3\bar{\alpha}^{2}}{1-\bar{\alpha}^{2}k^{2}}.
\end{equation}
In this regime, radial light rays at fixed $X$ and $\varphi$ can travel between the two AdS ends in either direction in finite Killing time. This gives an accelerating traversable wormhole. At saturation of the bound, two degenerate Killing horizons appear. For negative $\Lambda$ above this bound, the horizons reach the AdS boundaries, while a static passage persists close to $X=-1$.

Remarkably, in the vanishing-NUT sector, the surface where the Ricci scalar coefficient vanishes corresponds precisely to $R=2k$. Evaluating the radial function at this location, we obtain
\begin{equation}    \frac{F(2k)}{(2k)^4}=\frac{\Lambda_{\rm crit}-\Lambda}{3}.
\end{equation}
Consequently, this surface is timelike for $\Lambda<\Lambda_{\rm crit}$, null at $\Lambda=\Lambda_{\rm crit}$, and spacelike for $\Lambda>\Lambda_{\rm crit}$. At the critical value, it coincides with the degenerate Killing horizon resulting from the merger of the two horizons. In particular, both the traversable AdS wormhole and the cosmological bounce interpolate between regions with opposite signs of the effective gravitational coupling. Although the transformed geometry remains regular across this surface, the behavior of gravitational perturbations requires a separate investigation.

When both acceleration and NUT charge are present, the conformal factor in Eq.~\eqref{SuperCNUTmetric} turns the pole of the seed scalar into a second conformal infinity on the positive-scalar branch. Both boundaries are spacelike, null, or timelike for positive, zero, or negative seed cosmological constant, respectively. Wherever the map is regular, it preserves the axial defects and the causal character of closed azimuthal orbits. The traversability result above applies to the vanishing-NUT sector.

\section{Charged type D C-metric-NUT}\label{sec:VI}
We can extend the construction to Einstein--Maxwell theory with a conformally coupled scalar field by starting from the charged AM solution, also reported in Ref.~\cite{Anabalon:2009qt}. To this end, we supplement the action~\eqref{action} with the Maxwell term, adopting the normalization
\begin{equation}
    S_{\mathrm{EM}}=-\frac{1}{16\pi}\int \dd^{4}x\sqrt{-g}
    F_{\mu\nu}F^{\mu\nu},
    \quad F=\dd\mathcal{A}.
\end{equation}
The field equations then become
\begin{align}
G_{\mu\nu}+\Lambda g_{\mu\nu}&=\kappa T_{\mu\nu}+\frac{\kappa}{4\pi}\left(F_{\mu\rho}F_{\nu}{}^{\rho}-\frac{1}{4}g_{\mu\nu}F_{\rho\sigma}F^{\rho\sigma}\right),\nonumber\\
\nabla_{\mu}F^{\mu\nu}&=0, \qquad
    \Box\Phi=\frac{1}{6}R\Phi+4\lambda\Phi^{3},
\end{align}    
where the scalar energy-momentum tensor $T_{\mu\nu}$ is defined in Eq.~\eqref{Tmunu}.

Applying the coordinate transformation~\eqref{CoordinateRedef} to the charged seed yields the line element in Eq.~\eqref{Cnut-metric}, with the same functions $\Omega(r,x)$, $A(x)$, $\rho(r,x)^{2}$, $\Delta_{r}(r)$ and $\Delta_{x}(x)$ defined in Eq.~\eqref{metric-functions}. The scalar field and its coupling are now related to the electromagnetic parameters through
\begin{align}
a_{4}&=\frac{(1-\alpha^{2}b^{2})^{2}}{4n^{2}}-\frac{\Lambda}{3},\qquad\mathcal{B}=1-\frac{\kappa(c_{1}^{2}+c_{2}^{2})}{8\pi a_{4}},\nonumber\\
\lambda&=-\frac{\kappa\Lambda}{36\mathcal{B}}.
\end{align}
We restrict to $a_{4}\neq0$ and $\mathcal{B}>0$, corresponding to a real, nonvanishing scalar field.

The scalar field and the gauge potential are given by
\begin{align}
\Phi=\sqrt{\frac{6\mathcal{B}}{\kappa}}\frac{b\Omega}{r-m-\alpha b^{2}x},\qquad\mathcal{A}=\mathcal{A}_{t}\dd t+\mathcal{A}_{\varphi}\dd\varphi,
\end{align}
respectively, where the components of the latter read
        \begin{align}   \label{GaugeFieldChargedCnut}
\mathcal{A}_{t}\!&=\!\frac{n}{\rho^{2}}\!\left\{\!c_{1}A\!\left[\!(r-m)^{2}\!-b^{2}\right]\!+\!2nc_{2}(r\!-\!m)(1-\alpha^{2}b^{2}x^{2})\right\},\nonumber\\
\mathcal{A}_{\varphi}\!&=\!-\frac{2nx}{A}
\left[\mathcal{A}_t+c_2(m+\alpha b^2x)\right].
        \end{align}
Here, $b=\sqrt{m^{2}+n^{2}}$, and we performed a local gauge transformation that removes the term $(nc_{2}/\alpha)\dd\varphi$ from the transformed seed potential, ensuring a well-defined vanishing-acceleration limit. Notice that, for $c_2=0$, the gauge potential is proportional to the one-form $A(x)\dd t-2nx\dd\varphi$ appearing in the metric.

Although the metric retains its functional form, the electromagnetic parameters are linked to the scalar amplitude and the theory's couplings. In particular, for $\lambda\neq0$, they must satisfy
\begin{equation}
    c_{1}^{2}+c_{2}^{2}
    =\frac{8\pi a_{4}}{\kappa}
    \qty(1+\frac{\kappa\Lambda}{36\lambda}),
\end{equation}
The Maxwell field therefore cannot be regarded as an independent test field on the uncharged background. The modified scalar amplitude and the accompanying parameter constraints account for its backreaction.

Setting $c_{1}=c_{2}=0$ gives $\mathcal{B}=1$ and recovers the uncharged configuration discussed in~\autoref{sec:III}, together with $36\lambda+\kappa\Lambda=0$.

The apparent disappearance of the Maxwell field in the vanishing-NUT limit can be understood as follows. Taking $n\to0$ at fixed $c_{1}$ and $c_{2}$ gives $\mathcal{A}\to0$ and $\mathcal{B}\to1$. This behavior reflects the electromagnetic parametrization inherited from the seed solution, rather than a necessary relation between charge and NUT twist. Indeed, a finite Maxwell field survives this limit with $\hat{c}_{i}=nc_{i}$ held fixed. Up to the removal of a constant temporal component by a gauge transformation, the resulting potential is
\begin{equation}
    \mathcal{A}=-\frac{2m\hat{c}_{1}}{r}\dd t-\frac{2m\hat{c}_{2}x}{1+\alpha mx}\dd\varphi.
\end{equation}
The scalar field remains finite and is determined by
\begin{equation}
    \mathcal{B}_{0}=1-\frac{\kappa(\hat{c}_{1}^{2}+\hat{c}_{2}^{2})}{2\pi(1-\alpha^{2}m^{2})^{2}},\qquad \lambda=-\frac{\kappa\Lambda}{36\mathcal{B}_{0}}.
\end{equation}
Consequently, the static metric (at $n\to0$) admits a charge configuration.

The super-renormalizable mapping discussed in~\autoref{sec:V} also applies to these charged configurations as seeds, with the gauge potential transforming as $\bar{\mathcal{A}}=\sqrt{1-\xi^{2}}\mathcal{A}$. Appropriate limits of the resulting solutions recover the charged, super-renormalizably dressed configurations reported in Ref.~\cite{Barrientos:2022avi}.
\section{Discussion}\label{sec:VII}
In this work, we revisit the conformally dressed PD solution reported by Anabalón and Maeda~\cite{Anabalon:2009qt} and introduce a parametrization that makes its accelerating Taub--NUT sector explicit. The resulting configuration incorporates a NUT parameter, acceleration, and a cosmological constant, together with a nontrivial conformally coupled scalar field, while preserving the generic Petrov type D character of the seed geometry. The main contribution is clarifying the physical interpretation and limiting sectors of this exact family, providing an algebraically special counterpart to the accelerating NUT solutions with conformal scalar hair of Petrov type I.

The parametrization recovers several known configurations directly at the metric and scalar field level, despite the singular behavior of the original coordinate transformation in certain limits. The vanishing-acceleration limit yields the conformally dressed Taub--NUT solution~\cite{Bardoux:2013swa,Bhattacharya:2013hvm}, whereas the vanishing-NUT limit gives a static accelerating configuration. Setting both parameters to zero recovers the BBMB~\cite{Bekenstein:1974sf,Bocharova:1970} or MTZ~\cite{Martinez:2002ru,Martinez:2005di} solution, depending on the cosmological constant and the conformal self-interaction potential. These limits connect the different sectors without implying equivalence between the generic accelerating type D and type I families.

We have also examined whether the accelerating Taub--NUT solution admits an independent Kerr rotation parameter. Within the full $A^{+}$ ansatz, the field equations and the conditions imposed on the angular sector constrain the rotation parameter in terms of the mass, acceleration, and NUT parameter. An explicit coordinate transformation establishes local equivalence of the resulting configuration and the accelerating Taub--NUT solution constructed here. Furthermore, in the absence of acceleration, we establish an obstruction to a Kerr-like extension within the Carter ansatz, valid at arbitrary rotation and independently of the cosmological constant and scalar self-coupling. A rotating generalization of the BBMB and MTZ solutions therefore requires additional metric degrees of freedom.

We have also applied the solution-generating conformal mapping developed in Ref.~\cite{Ayon-Beato:2015ada}, using the accelerating type D solution with a NUT parameter as the seed. The resulting couplings remain correlated through the seed constraint, and the global interpretation of the transformed geometries requires a separate analysis, particularly where the mapping becomes singular. We also explored the extension to Maxwell fields. Although the metric retains its functional form and the scalar profile is modified only through its amplitude, the relations among the electromagnetic parameters, integration constants, and scalar self-coupling change accordingly. These relations encode the electromagnetic backreaction within the coupled system. A finite charged static limit is recovered by appropriately rescaling the electromagnetic parameters as the NUT parameter vanishes.

An intriguing feature of the transformed solutions is the existence of a surface across which the effective gravitational coupling changes sign. In the vanishing-NUT limit, this surface coincides with the degenerate Killing horizon at the critical value of the cosmological constant. The implications of this behavior for the perturbative stability of the accelerating wormhole and bouncing cosmologies deserve further investigation.

Several questions remain open. A more complete characterization of these solutions requires specifying the admissible parameter domains and global identifications. Their thermodynamic interpretation requires consistent definitions of conserved charges and careful treatment of contributions from axial defects and Misner strings. The recent vacuum study in Ref.~\cite{Hong:2026wjm} also motivates extending comparisons based on intrinsic horizon geometry and null geodesic dynamics to the scalar-dressed setting. Another challenging direction is to investigate whether analogous configurations exist in theories with non-Noetherian conformal scalar fields~\cite{Fernandes:2021dsb,Ayon-Beato:2023bzp,Ayon-Beato:2026uxb}, whose additional interactions may introduce qualitative features absent from the present family. It would also be worthwhile to explore extensions incorporating Yang--Mills fields and to apply the super-renormalizable mapping of~\autoref{sec:V} to the resulting configurations, following the approach of Ref.~\cite{Aviles:2026fsf}. Together with an analysis of perturbative stability, these investigations would clarify the physical scope of the solutions and their possible generalizations. Another interesting extension of the present construction would be to consider ModMax nonlinear electrodynamics, for which accelerating black holes have been constructed \cite{Barrientos:2022bzm}, as well as Taub--NUT configurations dressed with conformally coupled scalar fields \cite{Ayon-Beato:2024vph,Corral:2025npd}. However, our analysis indicates that extending the charged solution of \autoref{sec:VI} to ModMax while preserving the metric functions~\eqref{metric-functions} is obstructed if the electromagnetic backreaction is absorbed solely through a charge-dependent rescaling of the scalar field. Under these assumptions, the Einstein equations require the electromagnetic field to preserve the alignment of the Maxwell seed, which is incompatible with the ModMax field equations for generic nonvanishing-acceleration and NUT charge. Consequently, a ModMax extension appears to require modifying the metric structure and possibly the scalar field profile. Finally, in five dimensions, it would be interesting to determine whether conformally coupled scalar fields can support a magnetically charged black hole with a regular horizon and exterior.
The static and rotating black holes immersed in magnetic Bertotti--Robinson backgrounds~\cite{Cisterna:2026rdb,Cisterna:2026gxb} provide a starting point. We leave this possibility for future investigation.

\begin{acknowledgments}
The authors gratefully acknowledge insightful discussions with Adolfo Cisterna. B.~D.~thanks SECIHTI-M\'exico for the doctoral grant. The work of K.~M.~is funded by Beca Nacional de Doctorado ANID grant 21231943.
\end{acknowledgments}

\bibliography{biblio.bib}
\end{document}